\documentclass[reprint,superscriptaddress,floatfix,amsmath,amssymb,aps,prb]{revtex4-2}

\usepackage{graphicx}
\usepackage{dcolumn}
\usepackage{bm}
\usepackage{comment}

\usepackage[dvipsnames]{xcolor}
\usepackage[colorlinks]{hyperref}
\hypersetup{   
	linkcolor=NavyBlue, 
	urlcolor=blue,
    citecolor=NavyBlue,
	pdfstartview=
}
\usepackage{amsmath,braket,siunitx}
\usepackage{ulem}
\usepackage{tocvsec2}
\usepackage{graphicx}

\usepackage{orcidlink}

\begin{document}

\preprint{APS/123-QED}

\title{Reversal of Hong-Ou-Mandel Interference and Emergence of Coincidence Plateaus}
\author{E. Skirdova \orcidlink{0009-0005-5624-5685}}
\affiliation{
Dipartimento di Fisica ``A. Volta'', Universit\`a di Pavia, via Bassi 6, I-27100 Pavia (Italy)
}
\affiliation{
National Research Nuclear University MEPhI, Kashirskoe shosse 31, 115409 Moscow (Russia)
}

\author{D. Rinaldi \orcidlink{0009-0002-2562-0807}}
\affiliation{
Dipartimento di Fisica ``A. Volta'', Universit\`a di Pavia, via Bassi 6, I-27100 Pavia (Italy)
}

\author{D. Nigro \orcidlink{0000-0002-5689-0650}}
\affiliation{
Dipartimento di Fisica ``A. Volta'', Universit\`a di Pavia, via Bassi 6, I-27100 Pavia (Italy)
}

\author{R. L. Capurso~\orcidlink{0009-0005-8563-7338}}
\affiliation{
Dipartimento di Fisica, Universit\`a di Bari, I-70126 Bari (Italy)
}
\affiliation{
Istituto Nazionale di Fisica Nucleare (INFN), Sezione di Bari, 70125 Bari (Italy)
}

\author{M. Maffei~\orcidlink{0000-0001-5183-4716}}
\affiliation{ Université de Lorraine, CNRS, Laboratoire de Physique et Chimie Théoriques, 54500 Vandoeuvre-les-Nancy (France)
}

\author{P. Facchi~\orcidlink{0000-0001-9152-6515}}
\affiliation{
Dipartimento di Fisica, Universit\`a di Bari, I-70126 Bari (Italy)
}
\affiliation{
Istituto Nazionale di Fisica Nucleare (INFN), Sezione di Bari, 70125 Bari (Italy)
}

\author{G. Magnifico~\orcidlink{0000-0002-7280-445X}}
\affiliation{
Dipartimento di Fisica, Universit\`a di Bari, I-70126 Bari (Italy)
}
\affiliation{
Istituto Nazionale di Fisica Nucleare (INFN), Sezione di Bari, 70125 Bari (Italy)
}

\author{N. Voronova \orcidlink{0000-0001-7419-8820}}
\affiliation{
National Research Nuclear University MEPhI, Kashirskoe shosse 31, 115409 Moscow (Russia)
}
\affiliation{
Russian Quantum Center, Skolkovo IC, Bolshoy boulevard 30 bld. 1, 121205 Moscow (Russia)
}

\author{D. Gerace \orcidlink{0000-0002-7442-125X}}
\affiliation{
Dipartimento di Fisica ``A. Volta'', Universit\`a di Pavia, via Bassi 6, I-27100 Pavia (Italy)
}


\begin{abstract}
When two indistinguishable single photons independently impinge on a balanced linear beam splitter, destructive interference exactly suppresses coincidence events, giving rise to the celebrated Hong-Ou-Mandel (HOM) dip, a hallmark of the bosonic nature of light quanta. We show that this behavior is dramatically altered when the beam-splitting element itself is nonlinear at the quantum level. Considering a distributed beam splitter formed by two coupled waveguides with self-Kerr interactions, we develop a quantum theory of two-photon interference during propagation and derive a non perturbative closed-form expression for the coincidence probability. Our analytical framework accommodates arbitrary input wavepacket spectra and finite temporal delays between the incident photons, thereby accounting for partial distinguishability. Remarkably, photon-photon interactions can reverse the conventional HOM effect, transforming the characteristic coincidence dip into a structured HOM peak, signaling photon antibunching. For identical Gaussian wavepackets, this peak evolves into a remarkably flat coincidence plateau at specific values of the nonlinear interaction strength, revealing robust photon antibunching over temporal delays comparable to the photon coherence time. These analytical predictions are corroborated 
by time-bin and tensor-network simulations of a discretized model with a phenomenological, delay-dependent interaction.
Our results establish distributed optical nonlinearities as a resource for engineering two-photon interference and its sensitivity to temporal distinguishability.
\end{abstract}

\maketitle

\begin{figure}[t]
\centering
\includegraphics[width=0.46\textwidth]{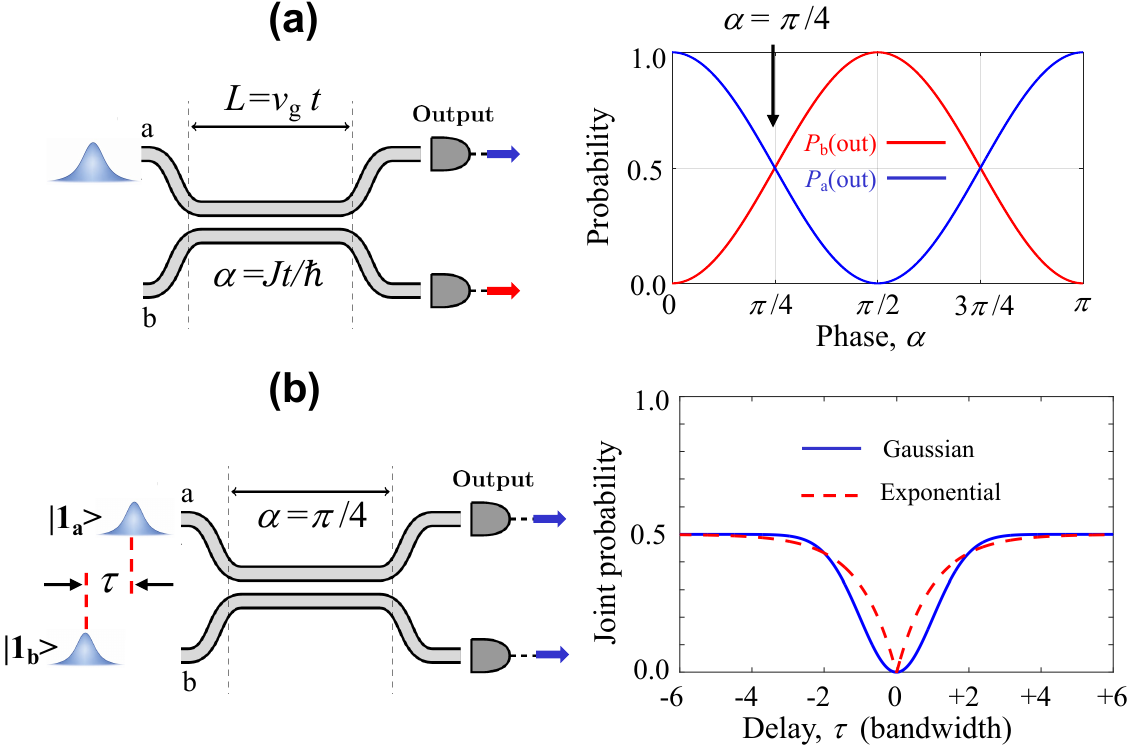}
    \caption{ 
    Single and two-particle quantum interference at a directional coupler: (a) single-photon wavepacket input with linear interference as a function of the beam splitting phase, $\alpha$ (i.e., propagation length or time across the coupling region), independent from the spectral distribution of the wavepacket; 
    (b) two single-photon wavepackets input at a balanced beam splitter (i.e., $\alpha=\pi/4$), with HOM dip in the cross-correlation between the two output ports as a function of their initial time delay, for two different wavepacket spectra.
    }
\label{fig:schematicHOM}
\end{figure}

\textit{Introduction}.
Quantum interference between individual photons lies at the heart of optical quantum information processing and photonic quantum technologies. A paradigmatic example is provided by the Hong-Ou-Mandel (HOM) effect, whereby two indistinguishable photons impinging on opposite ports of a balanced beam splitter always emerge together from the same output port owing to the destructive interference between the two probability amplitudes leading to photon splitting~\cite{HOM_PRL_1987,Ou-Hong-Mandel_OptComm_1987}. Beyond representing one of the most striking manifestations of the bosonic nature of light~\cite{Bouchard_RPP_2021}, HOM interference constitutes a fundamental resource for linear optical quantum computing~\cite{KLM_Nature_2001} and integrated quantum photonic architectures~\cite{Politi_Science_2008,Wang_OptComm_2014,Heeres_Nnano_2013,Maring_Nphot_2024}. Considerable effort has therefore been devoted to understanding the influence of spectral-temporal properties and photon distinguishability on two-photon interference~\cite{Mosley_PRL_2008,Cassemiro_NJP_2010,Kim_PRA_2013,Drago-Branczyk_CJP_2024}.
In particular, for single-photon wavepackets the known behavior is summarized in Fig.~\ref{fig:schematicHOM}. For single-photon input, the single-particle probability as a function of the directional coupler phase displays interference fringes as $P_a = \cos^2 (\alpha)$ and $P_b = \sin^2 (\alpha)$, see Fig.~\ref{fig:schematicHOM}a. 
For two-particle excitation, the cross-correlation at the output ports (i.e., the joint output probability) has been analytically derived for arbitrary wavepackets and time-delays by Drago and Branczyk~\cite{Drago-Branczyk_CJP_2024}, displaying a wavepacket-dependent HOM dip, as shown in Fig.~\ref{fig:schematicHOM}b.

More recently, increasing attention has been directed toward the interplay between quantum interference and photon-photon interactions~\cite{Luo_PRA_2021}. In fact, quantum nonlinear interferometers have been proposed for prospective applications in quantum information processing, revealing qualitatively new features inaccessible within linear optics~\cite{Nigro_CommPhys_2022,Scala_CommPhys_2024}. Yet, such proposals neglect the spectral distribution of single-photon wavepackets in the theoretical analysis. In parallel, the scattering of few-photon wavepackets from localized nonlinearities has provided valuable insight into the modification of HOM interference by quantum emitters and resonantly interacting systems~\cite{Longo_OE_2012,Mirza_OptComm_2015,Oehri_PRA_2015,Ralley2015_scirep,NjoyaMforifoum2025}. However, 
the case of a nonlinearity distributed continuously along the coupling region has remained largely unexplored. 
In fact, quantum nonlinearities are expected to fundamentally alter two-photon interference in a distributed beam splitter formed by coupled Kerr waveguides. 

In this Letter, we build on the previous analytic result~\cite{Drago-Branczyk_CJP_2024} by adding the distributed self-Kerr interaction, and we derive an analytic solution that is non-perturbative in the nonlinear strength within the two-particle sector. This solution allows for arbitrary wavepacket spectra and finite temporal delays, and shows that sufficiently large photon-photon interactions reverse the conventional HOM dip into a strongly correlated coincidence peak. Remarkably, this behavior extends over a whole temporal bandwidth, thereby implying strong robustness of photon correlations to initial single-photon wavepackets delays. Besides revealing an interaction-induced effective antibunching of photons, our results generalize those already known from the literature and suggest that departures from the ideal HOM response may serve as a sensitive witness of many-particle correlations, thereby providing a powerful route toward the characterization of correlated quantum states and nonlinear photonic devices. These interferometers can be realized in a great variety of platforms, configurations, and systems. The generality of our model applies to quantitatively analyze the effects of nonlinearities in alternative interferometric realizations, such as atomic and phononic ones~\cite{Lopes_Nature_2015,Toyoda_Nature_2015}.

\begin{figure*}[t]
    \centering
    \includegraphics[width=\textwidth]{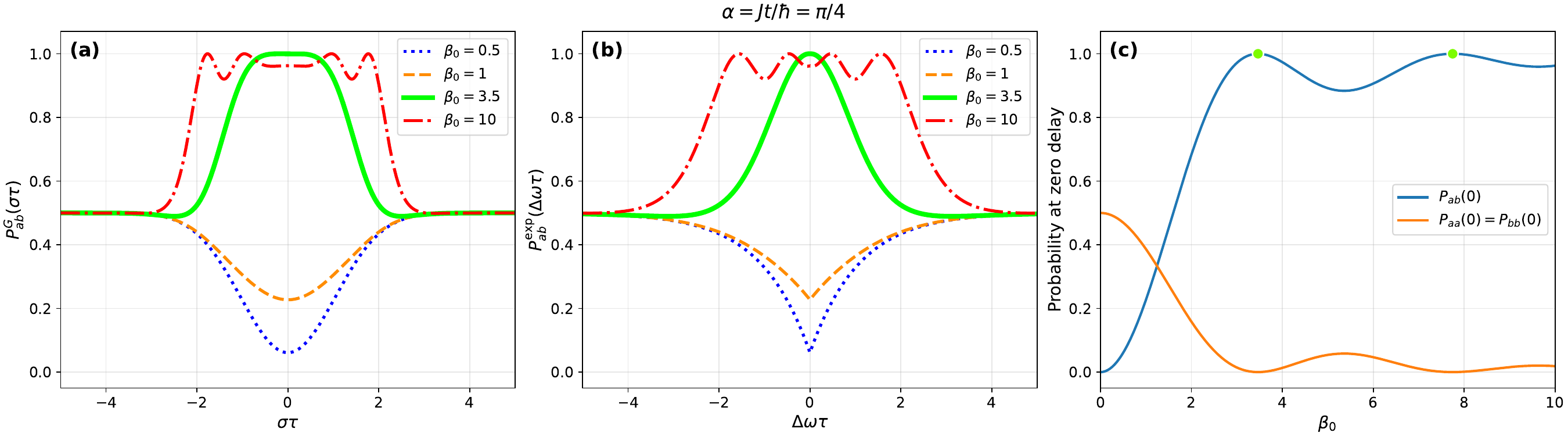}
    \caption{
    Coincidence probability for identical pairs of single-photon wavepackets, as analytically calculated from Eq.~\eqref{eq:probability} by assuming (a) Gaussian and (b) rising exponential input pulses, considering the balanced beam splitting condition ($\alpha=\pi/4$), for different values of the nonlinear interaction strength, i.e., 
    $\beta_0=0.5,1,3.5,10$.
    The dimensionless delay is $\sigma\tau$ in panel (a) and $\Delta\omega\tau$ in panel (b), respectively. (c) Output probabilities at zero temporal delay as a function of $\beta_0$, at the same value of $\alpha$. The blue curve shows the coincidence probability $P_{ab}(0)$, while the orange curve shows $P_{aa}(0)=P_{bb}(0)=[1-P_{ab}(0)]/2$. The light-green circles mark the values of $\beta_0$ at which the coincidence probability reaches unity, $P_{ab}(0)=1$. Identical Gaussian and exponentially rising pulses
    yield the same zero-delay curves at fixed $\beta_0$. The curves for $\beta_0=3.5$ are evidenced by thicker lines, for reasons discussed in the text.
    }
    \label{fig:hom_three_panels}
\end{figure*}

\textit{Theory and analytic solution}.
We consider a distributed beam splitter formed by two identical, lossless coupled waveguides, $a$ and $b$, each receiving a single-photon wavepacket with spectral amplitude $f(\omega)$ and $g(\omega)$, respectively, with temporal delay $\tau$ between them. 
The inter-waveguide coupling, quantified as the Hamiltonian parameter $J$, allows photons to tunnel between the two waveguides while preserving their frequency, whereas nonlinear interactions act when both photons occupy the same waveguide. We assume a linear dispersion relation, $p=\hbar\omega/c$, with $c$ the propagation velocity. In addition to the linear case summarized in Fig.~\ref{fig:schematicHOM}, here we also assume a two-photon scattering kernel, $\mu(\widetilde\omega)=\mu$, that is independent of the transferred frequency $\widetilde\omega$; $\mu$ has units of energy times length.
Under these assumptions, the system Hamiltonian reads
\begin{align}
\hat H={}&
\sum_{\omega}\hbar\omega
\left(\hat a_{\omega}^{\dagger}\hat a_{\omega}
+\hat b_{\omega}^{\dagger}\hat b_{\omega}\right)
\nonumber\\
&+J\sum_{\omega}
\left(\hat a_{\omega}^{\dagger}\hat b_{\omega}
+\hat b_{\omega}^{\dagger}\hat a_{\omega}\right)
+\hat H_{\mathrm{NL}},
\label{eq:hamiltonian}
\end{align}
in which 
\begin{equation}
\hat H_{\mathrm{NL}}={}
\frac{\mu}{L}
\sum_{\hat{c}=\hat{a},\hat{b}}\sum_{\omega_1,\omega_2,\widetilde\omega}
\hat c_{\omega_1}^{\dagger}\hat c_{\omega_2}^{\dagger}
\hat c_{\omega_2+\widetilde\omega}
\hat c_{\omega_1-\widetilde\omega} \, .
\label{eq:nonlinear_hamiltonian}
\end{equation}
Here, $\hat a_\omega$ and $\hat b_\omega$ annihilate a photon at frequency $\omega$ in the corresponding waveguide, and $L$ is the quantization length. The first two terms describe free propagation and tunneling, respectively. The Hamiltonian term in Eq.~\eqref{eq:nonlinear_hamiltonian} 
describes the nonlinear interactions within each waveguide, allowing frequency exchange between the photons while conserving their total energy.

Essentially, a temporal delay between the two input photons reduces the overlap between the initial wavepackets, introducing partial distinguishability of the two photons. {For a single photon entering the waveguide $b$, the time delay $\tau$ can be simply accounted for by adding a phase to the creation operator: $\hat b^\dagger_\omega \to \hat b^\dagger_\omega e^{-i\omega\tau}$~\cite{Drago-Branczyk_CJP_2024}. As a result, the overlap between the two injected photons can be} 
quantified by introducing the parameter 
\begin{equation}\label{eq:overlap}
 q(\tau)=\left|\frac{2\pi c}{L}\int
 f(\omega)g^*(\omega)e^{i\omega\tau}d\omega\right|^2 \, ,
\end{equation}
in which the spectral amplitudes satisfy the normalization $\int |f(\omega)|^2d\omega=\int |g(\omega)|^2d\omega=L/(2\pi c)$. A detailed derivation of Eq.~\eqref{eq:overlap} will be provided in additional material, following publication. The value $q=1$ corresponds to identical spectral wavepackets, whereas $q=0$ indicates zero overlap. 
On the other hand, the temporal delay also affects the nonlinear interaction, whose strength depends on the overlap between the temporal probability densities of the two propagating wavepackets when both photons occupy the same guiding channel.
Introducing the temporal amplitudes $F(s)$ and $G_\tau(s)$ as the Fourier transforms of $f(\omega)$ and $g(\omega)e^{-i\omega\tau}$, respectively, with the convention $F(s)=(2\pi)^{-1/2}\int f(\omega)e^{-i\omega s}d\omega$, this $\tau$-dependent interaction can be formally written as
\begin{equation}\label{eq:interaction}
 \begin{aligned}
 \Tilde{U}(\tau)&=\frac{\mu}{c}\lambda(\tau),\\
 \lambda(\tau)&=\left(\frac{2\pi c}{L}\right)^2
 \int |F(s)|^2|G_\tau(s)|^2ds \, ,
 \end{aligned}
\end{equation}
in which $\tilde{U}$ is an effective delay-dependent nonlinear energy scale.

Hence, while $q$ quantifies the overlap responsible for interference due to linear exchange, $\lambda$ determines the interaction strength through the overlap of the temporal probability densities between the two wavepackets. Therefore, a finite delay modifies the effective interaction even when the interaction kernel is constant. The two overlaps are distinct: for Gaussian wavepackets at fixed spectral widths, increasing the relative detuning of their central frequencies reduces $q$ while leaving $\lambda$ unchanged, under the assumption $\mu(\widetilde\omega)=\mu$. Further details on these overlap functions will be reported in additional material upon publication.

The role of the effective interaction is to shift the energy of states with both photons in the same waveguide relative to states with one photon in each waveguide. This energy difference changes the transfer of probability between the two types of states, and the relative phase accumulated during propagation.
To calculate the output probabilities, we project the two-photon dynamics onto four wavepacket states: two with both photons in waveguide $a$ or $b$, and two with one photon in each waveguide, differing in which wavepacket occupies which waveguide. The projection keeps the wavepacket shapes fixed: $\hat H_{\rm NL}$ enters only through its expectation value in the same-waveguide states, and the frequency redistribution it generates outside this subspace is neglected.
 The latter two states have a mutual overlap $q(\tau)$, which must be accounted for in the evolution and in the calculation of detection probabilities.
We then introduce the dimensionless propagation time $\alpha=Jt/\hbar$ (see also Fig.~\ref{fig:schematicHOM}), in which $t$ defines the time spent in the coupler region, and the interaction parameter $d(\tau)=\Tilde{U}(\tau)/\{J[1+q(\tau)]\}$. Deferring the full derivation to additional material to be made available after publication, we obtain the coincidence probability in the compact form
\begin{equation}
\label{eq:probability}
 P_{ab}(\tau)=1-\frac{1+q(\tau)}{2[1+d^2(\tau)]}
 \sin^2\!\left[2\alpha\sqrt{1+d^2(\tau)}\right] \, .
\end{equation}
Due to waveguide symmetry and conservation of the total probability, the probabilities of detecting both photons at the same output port can be simply derived as~\cite{Drago-Branczyk_CJP_2024} 
$ P_{aa}(\tau)=P_{bb}(\tau)=[1-P_{ab}(\tau)]/{2}$,
in which $P_{aa}$ and $P_{bb}$ denote the probabilities of both photons leaving through waveguides $a$ and $b$, respectively. 
The projection is exact when the interaction range exceeds the extent of the two-photon wavefunction, so that the interaction energy does not depend on the photon separation. For a contact interaction and linear dispersion the exact dynamics differs qualitatively: the separation of the two photons is conserved, and the interaction acts only on coincident photons, a set of zero measure. 

Equation~\eqref{eq:probability} shows that photon-photon interactions affect two-photon interference in two distinct ways: they modify both the amplitude of the coincidence oscillations and the phase accumulated during propagation. Their interplay gives rise to a qualitatively different interference pattern, including the reversal of the conventional HOM dip and the emergence of structured coincidence maxima.
In fact, the factor $1/(1+d^2)$ reduces the maximum probability of finding both photons in the same waveguide, while $\sqrt{1+d^2}$ modifies the frequency of the oscillations. Varying the temporal delay $\tau$ changes both $q(\tau)$ and $\tilde{U}(\tau)$, and therefore the parameter $d(\tau)$. At a fixed propagation time, this changes the oscillation phase $2\alpha\sqrt{1+d^2(\tau)}$. For sufficiently strong interactions, this delay-dependent phase can give rise to additional maxima and minima in the coincidence probability. In particular, $P_{ab}=1$ is reached when the sine term vanishes, corresponding to an output state with one photon in each waveguide and no same-waveguide component.

The analytic dependence of these effects on the temporal delay is determined by the specific wavepacket lineshape. In Fig.~\ref{fig:hom_three_panels} we explicitly report two examples, but the formalism is general and can be applied to arbitrary wavepackets, for varying nonlinearity quantified by the dimensionless parameter $\beta_0={\tilde{U}(0)}/{J}$. 
For identical Gaussian spectral amplitudes, $f=g\propto e^{-(\omega-\omega_0)^2/(2\sigma^2)}$, the overlaps are analytically given as $q=e^{-\sigma^2\tau^2/2}$ and $\lambda=\sigma q/\sqrt{2\pi}$, respectively. For identical exponentially rising pulses, $F(s)\propto e^{\Delta\omega s/2}\Theta(-s)$ with $\Delta\omega>0$, one obtains $q=e^{-\Delta\omega|\tau|}$ and $\lambda=\Delta\omega q/2$, respectively. In both cases $\tilde U(\tau)/\tilde U(0)=q(\tau)$, so that $d(\tau)=\beta_0\,q(\tau)/[1+q(\tau)]$.
For these pulses, the spectral lineshape and width determine how rapidly both the overlap and the effective interaction decrease as the relative delay increases. In the noninteracting limit, i.e., $\beta_0=0$, a balanced coupler with $\alpha=\pi/4$ recovers the conventional HOM relation, $P_{ab}=(1-q)/2$ (see, e.g., Fig.~\ref{fig:schematicHOM}). For well-separated wavepackets, both $q$ and $\tilde{U}$ vanish, and the coincidence probability approaches the balanced-coupler background, $P_{ab}=1/2$. Our analytic results for $\beta_0=0$ coincide with those obtained before~\cite{Drago-Branczyk_CJP_2024}.
Sample plots for $\beta_0 \neq 0$ are shown in Fig.~\ref{fig:hom_three_panels}(a,b), which generalize the results of Ref.~\cite{Drago-Branczyk_CJP_2024} to all orders in the nonlinear interaction strength.  
At zero delay the coincidence probability oscillates as a function of the nonlinearity and converges to $P_{ab}=1$ (i.e., $P_{aa}=0$) for $\beta_0\to\infty$, as shown in Fig.~\ref{fig:hom_three_panels}(c). For $\alpha=\pi/4$ it reaches unity exactly at $\beta_{0,n}=2\sqrt{4n^2-1}$, i.e., $\beta_{0,1}=2\sqrt3\simeq3.464$ and $\beta_{0,2}=2\sqrt{15}\simeq7.746$. The derivation of these conditions will be presented in additional material upon publication. These zero-delay curves are the same for any wavepacket shape at fixed $\beta_0$, because $\beta_0$ already contains $\lambda(0)$; at fixed $\mu$ and $J$, the bandwidth sets the value of $\beta_0$.
These results confirm the behavior already obtained in the single-mode case (i.e., no spectral distribution of single-photon wavepackets)~\cite{Nigro_CommPhys_2022}. 




\textit{Discretized model and its numerical solutions}.
Here we report a numerical benchmarking of the analytic result obtained above. 
The simulations of the systems described in Fig.~\ref{fig:schematicHOM} are based on a time-discretized model. A full account of its derivation and numerical implementation will be made available in additional material upon publication.
Discretizing the contact interaction~\eqref{eq:nonlinear_hamiltonian} produces an on-site term proportional to $1/\Delta t$; we therefore adopt a different, phenomenological interaction that is constant in the time difference $t-t'$ and is modulated by the overlap of the two input wavepackets. The resulting discretized Hamiltonian reads
\begin{equation}
    \label{eq:discretizedHamiltonian}
    \begin{split}
            &\hat{H}_{\text{tot}}(\tau) = \hbar\omega_0\!\!\!\!\! \sum_{n=1; \, \hat{c}=\hat{a},\hat{b}}^N \!\!\!\!\!\hat{c}_n^\dagger \hat{c}_n + J\sum_{n=1}^{N}(\hat{a}^\dagger_n \hat{b}_{n} + \hat{a}_n \hat{b}^\dagger_{n}  ) \\[-5pt] 
            & +\beta_0J \biggl[\sum_{\substack{n = 1\\\hat{c}=\hat{a},\hat{b}}}^N \hat{c}^\dagger_{n}  \hat{c}^\dagger_{n}\hat{c}_{n} \hat{c}_{n}
            \! + \Upsilon(\tau) \!\!\!\!\!\!\!\!\!\! \sum_{\substack{n_1,n_2 = 1;\,n_1\neq n_2\\\hat{c}=\hat{a},\hat{b}}}^N 
            \!\!\!\!\!\!\!\!\! \hat{c}^\dagger_{n_1}  \hat{c}^\dagger_{n_2}\hat{c}_{n_2} \hat{c}_{n_1} \!\biggr]\!,
    \end{split}
\end{equation}
in which time is discretized into $N$ bins and $\Upsilon(\tau)=\big|\int F^{*}(t)\,G_\tau(t)\,dt\big|$ is the amplitude overlap of the two temporal normalized wavepackets, 
so that $\Upsilon(\tau)=\sqrt{q(\tau)}$, with $q$ given by Eq.~\eqref{eq:overlap}. Since 
$\sum_{n_1,n_2}\hat c^\dagger_{n_1}\hat c^\dagger_{n_2}\hat c_{n_2}\hat c_{n_1}=\hat N_c(\hat N_c-1)$, with $\hat N_c=\sum_n\hat c^\dagger_n\hat c_n$, two photons in the same waveguide interact with energy $2\beta_0J\Upsilon(\tau)$ independently of their separation, up to a correction of order $\Delta t$ from the on-site term. At $\tau=0$ the interaction reduces exactly to $\beta_0J\sum_{c}\hat N_c(\hat N_c-1)$, so $\beta_0$ coincides with the parameter defined above and the two models agree at zero delay by construction.

\begin{figure}[t]
\centering
\includegraphics[width=0.46\textwidth]{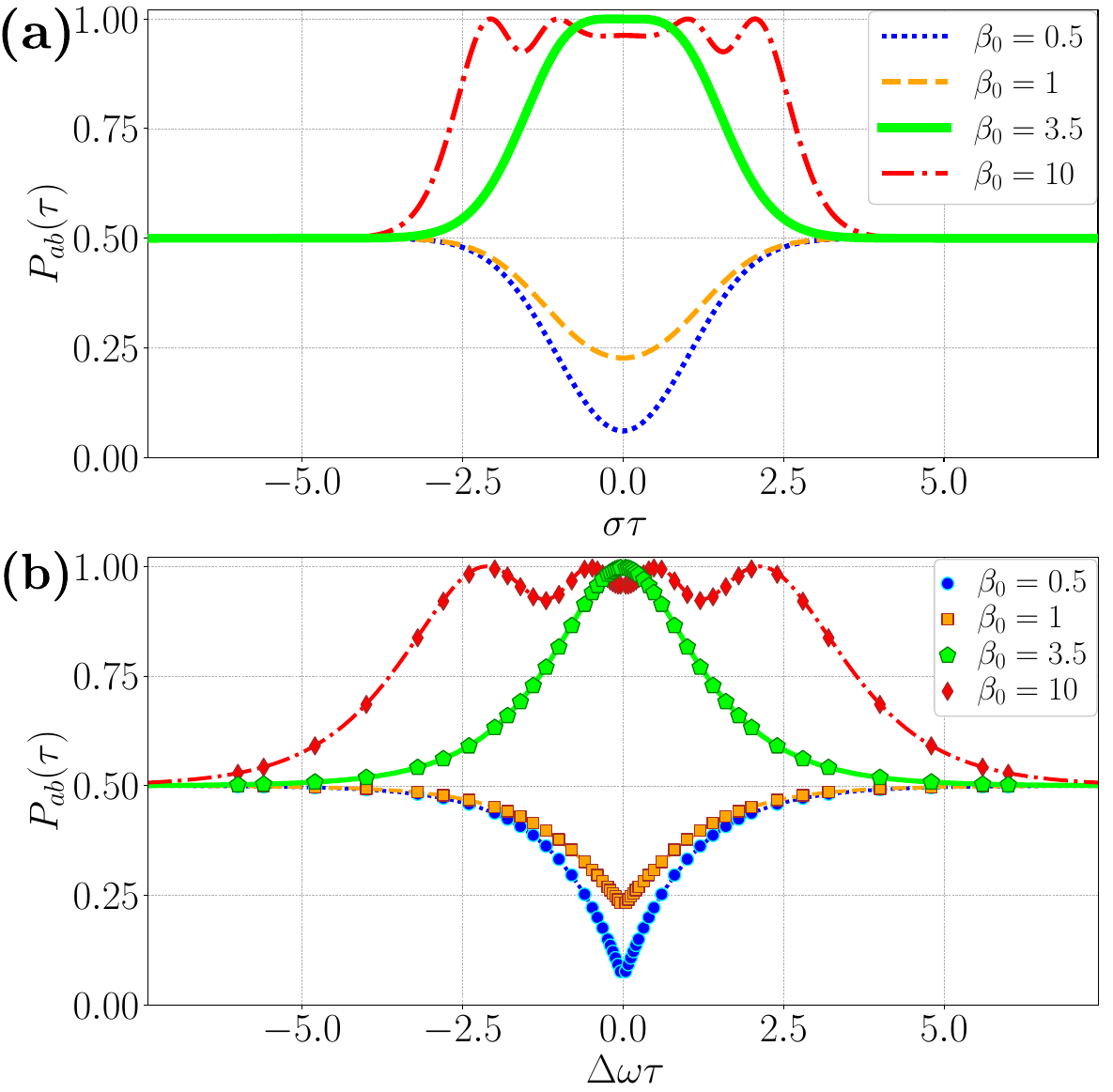}
\caption{
Coincidence probability for identical single-photon wavepackets calculated numerically for different values of the nonlinear interaction strength, (a) for Gaussian inputs, obtained via time-bin formalism (lines), and (b) for exponential wavepackets, obtained either via time-bin formalism (lines) or by using tensor networks (scatter points). The curves corresponding to $\beta_0=3.5$ are evidenced with thicker lines/points.}
\label{fig:numericalHOM}
\end{figure}

The time evolution through the latter Hamiltonian is numerically solved by two  different approaches. One is based on the time-bin formalism~\cite{Heuck_PRA_2020, krastanov2022controlled, cilluffo_collisionalPRR, Loudon_book_2000}, here extending previous formulations~\cite{BundgaardNielsen_Quantum_2025, waveguideqed_ONLINE_REPOSITORY} to take into account the distributed Kerr-type nonlinearity of the model; the other is based on a tensor network formalization~\cite{PhysRevLett.116.093601, PhysRevResearch.3.023030, gtf6-zb57, lp1b-yswm, Capurso_2026}. 
The results obtained via the time-bin formalism (lines) are summarized in Fig.~\ref{fig:numericalHOM} for the balanced beam splitter case. In analogy to the plots shown in Fig.~\ref{fig:hom_three_panels}, here we focus on two different single-photon wavepacket shapes, namely Gaussian and exponential, whose results are shown in Figs.~\ref{fig:numericalHOM}(a) and~\ref{fig:numericalHOM}(b), respectively.
Despite the different assumptions on the nonlinear interaction shape, the numerical model provides predictions compatible with the analytic solution reported in Fig.~\ref{fig:hom_three_panels}, and the agreement is remarkable in the limit of short delays and low-to-intermediate nonlinearities.
The two models differ only in the delay dependence of the effective interaction. In the continuum limit the discretized model yields Eq.~\eqref{eq:probability} with $d(\tau)=\beta_0\sqrt{q(\tau)}/2$, whereas the projected model gives $d(\tau)=\beta_0\,q(\tau)/[1+q(\tau)]$. The two expressions coincide at $\tau=0$ and to first order in $1-q$, which explains the close agreement at short delays. At larger delays the numerical effective interaction is stronger and the structures extend to longer delays. However, all the main features are qualitatively reproduced for every value of the nonlinear interaction strength, and in particular the reversal of the HOM dip and the flat top around $\tau=0$, thus confirming the new physics arising from this model. 
A more extensive comparison between the analytical and numerical models will be provided in additional material following publication.

To further benchmark these results independently, we apply a tensor network implementation to solve for the model of nonlinear beam splitter [scatter points in Fig.~\ref{fig:numericalHOM}(b) for exponential pulses], which allows us to generate single-photon wavepackets by the spontaneous decay of two-level emitters.
Their exponentially decaying envelopes are the time-reversed pulses of Fig.~\ref{fig:hom_three_panels}(b), which leaves $q$ and $\lambda$ unchanged. The results obtained with this alternative method match perfectly the ones obtained with the time-bin formalism, as shown in Fig.~\ref{fig:numericalHOM}(b). 
In summary, the two alternative descriptions allow us to reproduce similar characteristic features of the nonlinear HOM effect, which we discuss in the following.

\textit{Discussion and conclusions}.
As already anticipated, the main result of the present work concerns the reversal of the HOM dip, induced by the presence of strong photon-photon interactions. However, this is not the only relevant conclusion to be drawn. 
In fact, and somewhat unexpectedly, the reversal of the coincidence dip does not simply produce a ``HOM peak'' in the probability of detecting one photon in each output port, as a function of the initial delay between the two input wavepackets. Instead, as it evidently emerges from the results of Figs.~\ref{fig:hom_three_panels} and~\ref{fig:numericalHOM}, the $\tau$-dependent probability evolves into a structured maximum on increasing nonlinear strength, developing secondary maxima, and with the value at $\tau=0$ oscillating towards the asymptotic condition $P_{ab} (0) \to 1$ (full antibunching), following also the result shown in Fig.~\ref{fig:hom_three_panels}(c). 
The latter behavior is quite expected and well understood, as also reported previously in the single-mode case~\cite{Nigro_CommPhys_2022}: for $\beta_0\gg 1$, single-photon repulsion from propagating within the same waveguide ultimately yields  unit probability of detecting a single photon in one output port and the other one at the second port. 
Much less trivial is the behavior at finite $\tau$, where strong anticorrelations seem to extend for a full bandwidth of the spectrally distributed wavepackets, and well beyond (compare Figs.~\ref{fig:hom_three_panels} and \ref{fig:numericalHOM}).

Most interestingly, 
for values of the nonlinear interaction parameter $\beta_0$ corresponding to the maxima in Fig.~\ref{fig:hom_three_panels}(c) (see highlighting markers in the plot), the behavior of $P_{ab}(\tau)$ for Gaussian wavepacket excitation exhibit a clear flattening, with $P_{ab}(\tau)\simeq 1$ for time-delays ranging over $\Delta\tau\sim 1/\sigma$, as evident from the highlighted curve (green line) in Fig.~\ref{fig:hom_three_panels}a. A detailed quantitative analysis of the correlation plateaus in $P_{ab}(\tau)$ at values of $\beta_0$ for which $P_{ab}(0)\simeq 1$ will be made available after publication. The latter result is particularly relevant, since it preludes to a strong robustness of single-photon correlations to time-delays of single-photon wavepackets, within their temporal bandwidth. Interestingly, also for the exponential wavepacket the condition $P_{ab}(0)\simeq 1$ corresponds to a much smoother behavior of $P_{ab}(\tau)$ around its peak, as opposed to the strongly cusp-like HOM dip, highlighted by thicker curves and scatterers in Figs.~\ref{fig:hom_three_panels}(b) and~\ref{fig:numericalHOM}(b).

In conclusion, we have demonstrated that photon-photon interactions can fundamentally reverse Hong-Ou-Mandel interference in a distributed nonlinear beam splitter, transforming the conventional coincidence dip into a structured peak associated with strong photon antibunching. Our  analytic solution, valid for arbitrary wavepacket spectra, nonlinear strength, and finite temporal delays of the two impinging photons, reveals that suitably engineered nonlinear interactions can also stabilize these correlations against temporal mismatch. 


\textit{Acknowledgments}. 
DR and DG are grateful to D. Cilluffo for thorough scientific conversations. DR is also 
indebted to A. Viola for endless illuminating discussions, and to  
G. Candreva, L. Frau,  A. E. Mazzarone, E. Tumbiolo for continuous exchange of ideas. 
DR and DG acknowledge partial support from the `National Centre For HPC, Big Data and Quantum Computing', and by the `National Quantum Science Technology Institute' (NQSTI)  within the Italian `Piano Nazionale di Ripresa e Resilienza (PNRR)'. 
RLC, PF, and GM acknowledge support from INFN through the project ``QUANTUM'', from the Italian funding within the ``Budget MUR - Dipartimenti di Eccellenza 2023–2027'' - Quantum
Sensing and Modelling for One-Health (QuaSiModO), from Projects PN-RIC Q-SUD (Q-SUD B99H26000380007) and PN-RIC QUANTAS (SYNERGIA B99H26000410007), and they acknowledge computational resources provided by the University of Bari and the INFN cluster ReCaS~\cite{RECAS}. PF acknowledges support from the Italian National Group of Mathematical Physics (GNFM-INdAM). GM acknowledges support from INFN through the project ``NPQCD''.
NV acknowledges the financial support of the Foundation for the Advancement
of Theoretical Physics and Mathematics “BASIS” (grant No. 24--1--2--22--1).


\bibliography{biblio}

\begin{thebibliography}{34}%
\makeatletter
\providecommand \@ifxundefined [1]{%
 \@ifx{#1\undefined}
}%
\providecommand \@ifnum [1]{%
 \ifnum #1\expandafter \@firstoftwo
 \else \expandafter \@secondoftwo
 \fi
}%
\providecommand \@ifx [1]{%
 \ifx #1\expandafter \@firstoftwo
 \else \expandafter \@secondoftwo
 \fi
}%
\providecommand \natexlab [1]{#1}%
\providecommand \enquote  [1]{``#1''}%
\providecommand \bibnamefont  [1]{#1}%
\providecommand \bibfnamefont [1]{#1}%
\providecommand \citenamefont [1]{#1}%
\providecommand \href@noop [0]{\@secondoftwo}%
\providecommand \href [0]{\begingroup \@sanitize@url \@href}%
\providecommand \@href[1]{\@@startlink{#1}\@@href}%
\providecommand \@@href[1]{\endgroup#1\@@endlink}%
\providecommand \@sanitize@url [0]{\catcode `\\12\catcode `\$12\catcode
  `\&12\catcode `\#12\catcode `\^12\catcode `\_12\catcode `\%12\relax}%
\providecommand \@@startlink[1]{}%
\providecommand \@@endlink[0]{}%
\providecommand \url  [0]{\begingroup\@sanitize@url \@url }%
\providecommand \@url [1]{\endgroup\@href {#1}{\urlprefix }}%
\providecommand \urlprefix  [0]{URL }%
\providecommand \Eprint [0]{\href }%
\providecommand \doibase [0]{https://doi.org/}%
\providecommand \selectlanguage [0]{\@gobble}%
\providecommand \bibinfo  [0]{\@secondoftwo}%
\providecommand \bibfield  [0]{\@secondoftwo}%
\providecommand \translation [1]{[#1]}%
\providecommand \BibitemOpen [0]{}%
\providecommand \bibitemStop [0]{}%
\providecommand \bibitemNoStop [0]{.\EOS\space}%
\providecommand \EOS [0]{\spacefactor3000\relax}%
\providecommand \BibitemShut  [1]{\csname bibitem#1\endcsname}%
\let\auto@bib@innerbib\@empty
\bibitem [{\citenamefont {Hong}\ \emph {et~al.}(1987)\citenamefont {Hong},
  \citenamefont {Ou},\ and\ \citenamefont {Mandel}}]{HOM_PRL_1987}%
  \BibitemOpen
  \bibfield  {author} {\bibinfo {author} {\bibfnamefont {C.~K.}\ \bibnamefont
  {Hong}}, \bibinfo {author} {\bibfnamefont {Z.~Y.}\ \bibnamefont {Ou}},\ and\
  \bibinfo {author} {\bibfnamefont {L.}~\bibnamefont {Mandel}},\ }\bibfield
  {title} {\bibinfo {title} {Measurement of subpicosecond time intervals
  between two photons by interference},\ }\href
  {https://doi.org/10.1103/PhysRevLett.59.2044} {\bibfield  {journal} {\bibinfo
   {journal} {Phys. Rev. Lett.}\ }\textbf {\bibinfo {volume} {59}},\ \bibinfo
  {pages} {2044} (\bibinfo {year} {1987})}\BibitemShut {NoStop}%
\bibitem [{\citenamefont {Ou}\ \emph {et~al.}(1987)\citenamefont {Ou},
  \citenamefont {Hong},\ and\ \citenamefont
  {Mandel}}]{Ou-Hong-Mandel_OptComm_1987}%
  \BibitemOpen
  \bibfield  {author} {\bibinfo {author} {\bibfnamefont {Z.}~\bibnamefont
  {Ou}}, \bibinfo {author} {\bibfnamefont {C.}~\bibnamefont {Hong}},\ and\
  \bibinfo {author} {\bibfnamefont {L.}~\bibnamefont {Mandel}},\ }\bibfield
  {title} {\bibinfo {title} {Relation between input and output states for a
  beam splitter},\ }\href
  {https://doi.org/https://doi.org/10.1016/0030-4018(87)90271-9} {\bibfield
  {journal} {\bibinfo  {journal} {Optics Communications}\ }\textbf {\bibinfo
  {volume} {63}},\ \bibinfo {pages} {118} (\bibinfo {year} {1987})}\BibitemShut
  {NoStop}%
\bibitem [{\citenamefont {Bouchard}\ \emph {et~al.}(2020)\citenamefont
  {Bouchard}, \citenamefont {Sit}, \citenamefont {Zhang}, \citenamefont
  {Fickler}, \citenamefont {Miatto}, \citenamefont {Yao}, \citenamefont
  {Sciarrino},\ and\ \citenamefont {Karimi}}]{Bouchard_RPP_2021}%
  \BibitemOpen
  \bibfield  {author} {\bibinfo {author} {\bibfnamefont {F.}~\bibnamefont
  {Bouchard}}, \bibinfo {author} {\bibfnamefont {A.}~\bibnamefont {Sit}},
  \bibinfo {author} {\bibfnamefont {Y.}~\bibnamefont {Zhang}}, \bibinfo
  {author} {\bibfnamefont {R.}~\bibnamefont {Fickler}}, \bibinfo {author}
  {\bibfnamefont {F.~M.}\ \bibnamefont {Miatto}}, \bibinfo {author}
  {\bibfnamefont {Y.}~\bibnamefont {Yao}}, \bibinfo {author} {\bibfnamefont
  {F.}~\bibnamefont {Sciarrino}},\ and\ \bibinfo {author} {\bibfnamefont
  {E.}~\bibnamefont {Karimi}},\ }\bibfield  {title} {\bibinfo {title}
  {Two-photon interference: the hong–ou–mandel effect},\ }\href
  {https://doi.org/10.1088/1361-6633/abcd7a} {\bibfield  {journal} {\bibinfo
  {journal} {Reports on Progress in Physics}\ }\textbf {\bibinfo {volume}
  {84}},\ \bibinfo {pages} {012402} (\bibinfo {year} {2020})}\BibitemShut
  {NoStop}%
\bibitem [{\citenamefont {Knill}\ \emph {et~al.}(2001)\citenamefont {Knill},
  \citenamefont {Laflamme},\ and\ \citenamefont {Milburn}}]{KLM_Nature_2001}%
  \BibitemOpen
  \bibfield  {author} {\bibinfo {author} {\bibfnamefont {E.}~\bibnamefont
  {Knill}}, \bibinfo {author} {\bibfnamefont {R.}~\bibnamefont {Laflamme}},\
  and\ \bibinfo {author} {\bibfnamefont {G.~J.}\ \bibnamefont {Milburn}},\
  }\bibfield  {title} {\bibinfo {title} {A scheme for efficient quantum
  computation with linear optics},\ }\href {https://doi.org/10.1038/35051009}
  {\bibfield  {journal} {\bibinfo  {journal} {Nature}\ }\textbf {\bibinfo
  {volume} {409}},\ \bibinfo {pages} {46} (\bibinfo {year} {2001})}\BibitemShut
  {NoStop}%
\bibitem [{\citenamefont {Politi}\ \emph {et~al.}(2008)\citenamefont {Politi},
  \citenamefont {Cryan}, \citenamefont {Rarity}, \citenamefont {Yu},\ and\
  \citenamefont {O'Brien}}]{Politi_Science_2008}%
  \BibitemOpen
  \bibfield  {author} {\bibinfo {author} {\bibfnamefont {A.}~\bibnamefont
  {Politi}}, \bibinfo {author} {\bibfnamefont {M.~J.}\ \bibnamefont {Cryan}},
  \bibinfo {author} {\bibfnamefont {J.~G.}\ \bibnamefont {Rarity}}, \bibinfo
  {author} {\bibfnamefont {S.}~\bibnamefont {Yu}},\ and\ \bibinfo {author}
  {\bibfnamefont {J.~L.}\ \bibnamefont {O'Brien}},\ }\bibfield  {title}
  {\bibinfo {title} {Silica-on-silicon waveguide quantum circuits},\ }\href
  {https://doi.org/10.1126/science.1155441} {\bibfield  {journal} {\bibinfo
  {journal} {Science}\ }\textbf {\bibinfo {volume} {320}},\ \bibinfo {pages}
  {646} (\bibinfo {year} {2008})}\BibitemShut {NoStop}%
\bibitem [{\citenamefont {Wang}\ \emph {et~al.}(2014)\citenamefont {Wang},
  \citenamefont {Santamato}, \citenamefont {Jiang}, \citenamefont {Bonneau},
  \citenamefont {Engin}, \citenamefont {Silverstone}, \citenamefont {Lermer},
  \citenamefont {Beetz}, \citenamefont {Kamp}, \citenamefont {Höfling},
  \citenamefont {Tanner}, \citenamefont {Natarajan}, \citenamefont {Hadfield},
  \citenamefont {Dorenbos}, \citenamefont {Zwiller}, \citenamefont
  {O’Brien},\ and\ \citenamefont {Thompson}}]{Wang_OptComm_2014}%
  \BibitemOpen
  \bibfield  {author} {\bibinfo {author} {\bibfnamefont {J.}~\bibnamefont
  {Wang}}, \bibinfo {author} {\bibfnamefont {A.}~\bibnamefont {Santamato}},
  \bibinfo {author} {\bibfnamefont {P.}~\bibnamefont {Jiang}}, \bibinfo
  {author} {\bibfnamefont {D.}~\bibnamefont {Bonneau}}, \bibinfo {author}
  {\bibfnamefont {E.}~\bibnamefont {Engin}}, \bibinfo {author} {\bibfnamefont
  {J.~W.}\ \bibnamefont {Silverstone}}, \bibinfo {author} {\bibfnamefont
  {M.}~\bibnamefont {Lermer}}, \bibinfo {author} {\bibfnamefont
  {J.}~\bibnamefont {Beetz}}, \bibinfo {author} {\bibfnamefont
  {M.}~\bibnamefont {Kamp}}, \bibinfo {author} {\bibfnamefont {S.}~\bibnamefont
  {Höfling}}, \bibinfo {author} {\bibfnamefont {M.~G.}\ \bibnamefont
  {Tanner}}, \bibinfo {author} {\bibfnamefont {C.~M.}\ \bibnamefont
  {Natarajan}}, \bibinfo {author} {\bibfnamefont {R.~H.}\ \bibnamefont
  {Hadfield}}, \bibinfo {author} {\bibfnamefont {S.~N.}\ \bibnamefont
  {Dorenbos}}, \bibinfo {author} {\bibfnamefont {V.}~\bibnamefont {Zwiller}},
  \bibinfo {author} {\bibfnamefont {J.~L.}\ \bibnamefont {O’Brien}},\ and\
  \bibinfo {author} {\bibfnamefont {M.~G.}\ \bibnamefont {Thompson}},\
  }\bibfield  {title} {\bibinfo {title} {Gallium arsenide (gaas) quantum
  photonic waveguide circuits},\ }\href
  {https://doi.org/https://doi.org/10.1016/j.optcom.2014.02.040} {\bibfield
  {journal} {\bibinfo  {journal} {Optics Communications}\ }\textbf {\bibinfo
  {volume} {327}},\ \bibinfo {pages} {49} (\bibinfo {year} {2014})},\ \bibinfo
  {note} {special Issue on Nonlinear Quantum Photonics}\BibitemShut {NoStop}%
\bibitem [{\citenamefont {Heeres}\ \emph {et~al.}(2013)\citenamefont {Heeres},
  \citenamefont {Kouwenhoven},\ and\ \citenamefont
  {Zwiller}}]{Heeres_Nnano_2013}%
  \BibitemOpen
  \bibfield  {author} {\bibinfo {author} {\bibfnamefont {R.~W.}\ \bibnamefont
  {Heeres}}, \bibinfo {author} {\bibfnamefont {L.~P.}\ \bibnamefont
  {Kouwenhoven}},\ and\ \bibinfo {author} {\bibfnamefont {V.}~\bibnamefont
  {Zwiller}},\ }\bibfield  {title} {\bibinfo {title} {Quantum interference in
  plasmonic circuits},\ }\href {https://doi.org/10.1038/nnano.2013.150}
  {\bibfield  {journal} {\bibinfo  {journal} {Nature Nanotechnology}\ }\textbf
  {\bibinfo {volume} {8}},\ \bibinfo {pages} {719} (\bibinfo {year}
  {2013})}\BibitemShut {NoStop}%
\bibitem [{\citenamefont {Maring}\ \emph {et~al.}(2024)\citenamefont {Maring},
  \citenamefont {Fyrillas}, \citenamefont {Pont}, \citenamefont {Ivanov},
  \citenamefont {Stepanov}, \citenamefont {Margaria}, \citenamefont {Hease},
  \citenamefont {Pishchagin}, \citenamefont {Lema{\^\i}tre}, \citenamefont
  {Sagnes}, \citenamefont {Au}, \citenamefont {Boissier}, \citenamefont
  {Bertasi}, \citenamefont {Baert}, \citenamefont {Valdivia}, \citenamefont
  {Billard}, \citenamefont {Acar}, \citenamefont {Brieussel}, \citenamefont
  {Mezher}, \citenamefont {Wein}, \citenamefont {Salavrakos}, \citenamefont
  {Sinnott}, \citenamefont {Fioretto}, \citenamefont {Emeriau}, \citenamefont
  {Belabas}, \citenamefont {Mansfield}, \citenamefont {Senellart},
  \citenamefont {Senellart},\ and\ \citenamefont
  {Somaschi}}]{Maring_Nphot_2024}%
  \BibitemOpen
  \bibfield  {author} {\bibinfo {author} {\bibfnamefont {N.}~\bibnamefont
  {Maring}}, \bibinfo {author} {\bibfnamefont {A.}~\bibnamefont {Fyrillas}},
  \bibinfo {author} {\bibfnamefont {M.}~\bibnamefont {Pont}}, \bibinfo {author}
  {\bibfnamefont {E.}~\bibnamefont {Ivanov}}, \bibinfo {author} {\bibfnamefont
  {P.}~\bibnamefont {Stepanov}}, \bibinfo {author} {\bibfnamefont
  {N.}~\bibnamefont {Margaria}}, \bibinfo {author} {\bibfnamefont
  {W.}~\bibnamefont {Hease}}, \bibinfo {author} {\bibfnamefont
  {A.}~\bibnamefont {Pishchagin}}, \bibinfo {author} {\bibfnamefont
  {A.}~\bibnamefont {Lema{\^\i}tre}}, \bibinfo {author} {\bibfnamefont
  {I.}~\bibnamefont {Sagnes}}, \bibinfo {author} {\bibfnamefont {T.~H.}\
  \bibnamefont {Au}}, \bibinfo {author} {\bibfnamefont {S.}~\bibnamefont
  {Boissier}}, \bibinfo {author} {\bibfnamefont {E.}~\bibnamefont {Bertasi}},
  \bibinfo {author} {\bibfnamefont {A.}~\bibnamefont {Baert}}, \bibinfo
  {author} {\bibfnamefont {M.}~\bibnamefont {Valdivia}}, \bibinfo {author}
  {\bibfnamefont {M.}~\bibnamefont {Billard}}, \bibinfo {author} {\bibfnamefont
  {O.}~\bibnamefont {Acar}}, \bibinfo {author} {\bibfnamefont {A.}~\bibnamefont
  {Brieussel}}, \bibinfo {author} {\bibfnamefont {R.}~\bibnamefont {Mezher}},
  \bibinfo {author} {\bibfnamefont {S.~C.}\ \bibnamefont {Wein}}, \bibinfo
  {author} {\bibfnamefont {A.}~\bibnamefont {Salavrakos}}, \bibinfo {author}
  {\bibfnamefont {P.}~\bibnamefont {Sinnott}}, \bibinfo {author} {\bibfnamefont
  {D.~A.}\ \bibnamefont {Fioretto}}, \bibinfo {author} {\bibfnamefont {P.-E.}\
  \bibnamefont {Emeriau}}, \bibinfo {author} {\bibfnamefont {N.}~\bibnamefont
  {Belabas}}, \bibinfo {author} {\bibfnamefont {S.}~\bibnamefont {Mansfield}},
  \bibinfo {author} {\bibfnamefont {P.}~\bibnamefont {Senellart}}, \bibinfo
  {author} {\bibfnamefont {J.}~\bibnamefont {Senellart}},\ and\ \bibinfo
  {author} {\bibfnamefont {N.}~\bibnamefont {Somaschi}},\ }\bibfield  {title}
  {\bibinfo {title} {A versatile single-photon-based quantum computing
  platform},\ }\href {https://doi.org/10.1038/s41566-024-01403-4} {\bibfield
  {journal} {\bibinfo  {journal} {Nature Photonics}\ }\textbf {\bibinfo
  {volume} {18}},\ \bibinfo {pages} {603} (\bibinfo {year} {2024})}\BibitemShut
  {NoStop}%
\bibitem [{\citenamefont {Mosley}\ \emph {et~al.}(2008)\citenamefont {Mosley},
  \citenamefont {Lundeen}, \citenamefont {Smith}, \citenamefont {Wasylczyk},
  \citenamefont {U'Ren}, \citenamefont {Silberhorn},\ and\ \citenamefont
  {Walmsley}}]{Mosley_PRL_2008}%
  \BibitemOpen
  \bibfield  {author} {\bibinfo {author} {\bibfnamefont {P.~J.}\ \bibnamefont
  {Mosley}}, \bibinfo {author} {\bibfnamefont {J.~S.}\ \bibnamefont {Lundeen}},
  \bibinfo {author} {\bibfnamefont {B.~J.}\ \bibnamefont {Smith}}, \bibinfo
  {author} {\bibfnamefont {P.}~\bibnamefont {Wasylczyk}}, \bibinfo {author}
  {\bibfnamefont {A.~B.}\ \bibnamefont {U'Ren}}, \bibinfo {author}
  {\bibfnamefont {C.}~\bibnamefont {Silberhorn}},\ and\ \bibinfo {author}
  {\bibfnamefont {I.~A.}\ \bibnamefont {Walmsley}},\ }\bibfield  {title}
  {\bibinfo {title} {Heralded generation of ultrafast single photons in pure
  quantum states},\ }\href {https://doi.org/10.1103/PhysRevLett.100.133601}
  {\bibfield  {journal} {\bibinfo  {journal} {Phys. Rev. Lett.}\ }\textbf
  {\bibinfo {volume} {100}},\ \bibinfo {pages} {133601} (\bibinfo {year}
  {2008})}\BibitemShut {NoStop}%
\bibitem [{\citenamefont {Cassemiro}\ \emph {et~al.}(2010)\citenamefont
  {Cassemiro}, \citenamefont {Laiho},\ and\ \citenamefont
  {Silberhorn}}]{Cassemiro_NJP_2010}%
  \BibitemOpen
  \bibfield  {author} {\bibinfo {author} {\bibfnamefont {K.~N.}\ \bibnamefont
  {Cassemiro}}, \bibinfo {author} {\bibfnamefont {K.}~\bibnamefont {Laiho}},\
  and\ \bibinfo {author} {\bibfnamefont {C.}~\bibnamefont {Silberhorn}},\
  }\bibfield  {title} {\bibinfo {title} {Accessing the purity of a single
  photon by the width of the hong–ou–mandel interference},\ }\href
  {https://doi.org/10.1088/1367-2630/12/11/113052} {\bibfield  {journal}
  {\bibinfo  {journal} {New Journal of Physics}\ }\textbf {\bibinfo {volume}
  {12}},\ \bibinfo {pages} {113052} (\bibinfo {year} {2010})}\BibitemShut
  {NoStop}%
\bibitem [{\citenamefont {Kim}\ \emph {et~al.}(2013)\citenamefont {Kim},
  \citenamefont {Slattery}, \citenamefont {Kuo},\ and\ \citenamefont
  {Tang}}]{Kim_PRA_2013}%
  \BibitemOpen
  \bibfield  {author} {\bibinfo {author} {\bibfnamefont {Y.-S.}\ \bibnamefont
  {Kim}}, \bibinfo {author} {\bibfnamefont {O.}~\bibnamefont {Slattery}},
  \bibinfo {author} {\bibfnamefont {P.~S.}\ \bibnamefont {Kuo}},\ and\ \bibinfo
  {author} {\bibfnamefont {X.}~\bibnamefont {Tang}},\ }\bibfield  {title}
  {\bibinfo {title} {Conditions for two-photon interference with coherent
  pulses},\ }\href {https://doi.org/10.1103/PhysRevA.87.063843} {\bibfield
  {journal} {\bibinfo  {journal} {Phys. Rev. A}\ }\textbf {\bibinfo {volume}
  {87}},\ \bibinfo {pages} {063843} (\bibinfo {year} {2013})}\BibitemShut
  {NoStop}%
\bibitem [{\citenamefont {Drago}\ and\ \citenamefont
  {Brańczyk}(2024)}]{Drago-Branczyk_CJP_2024}%
  \BibitemOpen
  \bibfield  {author} {\bibinfo {author} {\bibfnamefont {C.}~\bibnamefont
  {Drago}}\ and\ \bibinfo {author} {\bibfnamefont {A.~M.}\ \bibnamefont
  {Brańczyk}},\ }\bibfield  {title} {\bibinfo {title} {Hong–ou–mandel
  interference: a spectral–temporal analysis},\ }\href
  {https://doi.org/10.1139/cjp-2023-0312} {\bibfield  {journal} {\bibinfo
  {journal} {Canadian Journal of Physics}\ }\textbf {\bibinfo {volume} {102}},\
  \bibinfo {pages} {411–421} (\bibinfo {year} {2024})}\BibitemShut {NoStop}%
\bibitem [{\citenamefont {Luo}\ \emph {et~al.}(2021)\citenamefont {Luo},
  \citenamefont {Santandrea}, \citenamefont {Stefszky}, \citenamefont
  {Sperling}, \citenamefont {Massaro}, \citenamefont {Ferreri}, \citenamefont
  {Sharapova}, \citenamefont {Herrmann},\ and\ \citenamefont
  {Silberhorn}}]{Luo_PRA_2021}%
  \BibitemOpen
  \bibfield  {author} {\bibinfo {author} {\bibfnamefont {K.-H.}\ \bibnamefont
  {Luo}}, \bibinfo {author} {\bibfnamefont {M.}~\bibnamefont {Santandrea}},
  \bibinfo {author} {\bibfnamefont {M.}~\bibnamefont {Stefszky}}, \bibinfo
  {author} {\bibfnamefont {J.}~\bibnamefont {Sperling}}, \bibinfo {author}
  {\bibfnamefont {M.}~\bibnamefont {Massaro}}, \bibinfo {author} {\bibfnamefont
  {A.}~\bibnamefont {Ferreri}}, \bibinfo {author} {\bibfnamefont {P.~R.}\
  \bibnamefont {Sharapova}}, \bibinfo {author} {\bibfnamefont {H.}~\bibnamefont
  {Herrmann}},\ and\ \bibinfo {author} {\bibfnamefont {C.}~\bibnamefont
  {Silberhorn}},\ }\bibfield  {title} {\bibinfo {title} {Quantum optical
  coherence: From linear to nonlinear interferometers},\ }\href
  {https://doi.org/10.1103/PhysRevA.104.043707} {\bibfield  {journal} {\bibinfo
   {journal} {Phys. Rev. A}\ }\textbf {\bibinfo {volume} {104}},\ \bibinfo
  {pages} {043707} (\bibinfo {year} {2021})}\BibitemShut {NoStop}%
\bibitem [{\citenamefont {Nigro}\ \emph {et~al.}(2022)\citenamefont {Nigro},
  \citenamefont {D'Ambrosio}, \citenamefont {Sanvitto},\ and\ \citenamefont
  {Gerace}}]{Nigro_CommPhys_2022}%
  \BibitemOpen
  \bibfield  {author} {\bibinfo {author} {\bibfnamefont {D.}~\bibnamefont
  {Nigro}}, \bibinfo {author} {\bibfnamefont {V.}~\bibnamefont {D'Ambrosio}},
  \bibinfo {author} {\bibfnamefont {D.}~\bibnamefont {Sanvitto}},\ and\
  \bibinfo {author} {\bibfnamefont {D.}~\bibnamefont {Gerace}},\ }\bibfield
  {title} {\bibinfo {title} {Integrated quantum polariton interferometry},\
  }\href {https://doi.org/10.1038/s42005-022-00810-9} {\bibfield  {journal}
  {\bibinfo  {journal} {Communications Physics}\ }\textbf {\bibinfo {volume}
  {5}},\ \bibinfo {pages} {34} (\bibinfo {year} {2022})}\BibitemShut {NoStop}%
\bibitem [{\citenamefont {Scala}\ \emph {et~al.}(2024)\citenamefont {Scala},
  \citenamefont {Nigro},\ and\ \citenamefont {Gerace}}]{Scala_CommPhys_2024}%
  \BibitemOpen
  \bibfield  {author} {\bibinfo {author} {\bibfnamefont {F.}~\bibnamefont
  {Scala}}, \bibinfo {author} {\bibfnamefont {D.}~\bibnamefont {Nigro}},\ and\
  \bibinfo {author} {\bibfnamefont {D.}~\bibnamefont {Gerace}},\ }\bibfield
  {title} {\bibinfo {title} {Deterministic entangling gates with nonlinear
  quantum photonic interferometers},\ }\href
  {https://doi.org/10.1038/s42005-024-01610-z} {\bibfield  {journal} {\bibinfo
  {journal} {Communications Physics}\ }\textbf {\bibinfo {volume} {7}},\
  \bibinfo {pages} {118} (\bibinfo {year} {2024})}\BibitemShut {NoStop}%
\bibitem [{\citenamefont {Longo}\ \emph {et~al.}(2012)\citenamefont {Longo},
  \citenamefont {Cole},\ and\ \citenamefont {Busch}}]{Longo_OE_2012}%
  \BibitemOpen
  \bibfield  {author} {\bibinfo {author} {\bibfnamefont {P.}~\bibnamefont
  {Longo}}, \bibinfo {author} {\bibfnamefont {J.~H.}\ \bibnamefont {Cole}},\
  and\ \bibinfo {author} {\bibfnamefont {K.}~\bibnamefont {Busch}},\ }\bibfield
   {title} {\bibinfo {title} {The hong-ou-mandel effect in the context of
  few-photon scattering},\ }\href {https://doi.org/10.1364/OE.20.012326}
  {\bibfield  {journal} {\bibinfo  {journal} {Opt. Express}\ }\textbf {\bibinfo
  {volume} {20}},\ \bibinfo {pages} {12326} (\bibinfo {year}
  {2012})}\BibitemShut {NoStop}%
\bibitem [{\citenamefont {Mirza}\ and\ \citenamefont {{van
  Enk}}(2015)}]{Mirza_OptComm_2015}%
  \BibitemOpen
  \bibfield  {author} {\bibinfo {author} {\bibfnamefont {I.~M.}\ \bibnamefont
  {Mirza}}\ and\ \bibinfo {author} {\bibfnamefont {S.}~\bibnamefont {{van
  Enk}}},\ }\bibfield  {title} {\bibinfo {title} {How nonlinear optical effects
  degrade hong–ou–mandel like interference},\ }\href
  {https://doi.org/https://doi.org/10.1016/j.optcom.2015.01.018} {\bibfield
  {journal} {\bibinfo  {journal} {Optics Communications}\ }\textbf {\bibinfo
  {volume} {343}},\ \bibinfo {pages} {172} (\bibinfo {year}
  {2015})}\BibitemShut {NoStop}%
\bibitem [{\citenamefont {Oehri}\ \emph {et~al.}(2015)\citenamefont {Oehri},
  \citenamefont {Pletyukhov}, \citenamefont {Gritsev}, \citenamefont
  {Blatter},\ and\ \citenamefont {Schmidt}}]{Oehri_PRA_2015}%
  \BibitemOpen
  \bibfield  {author} {\bibinfo {author} {\bibfnamefont {D.}~\bibnamefont
  {Oehri}}, \bibinfo {author} {\bibfnamefont {M.}~\bibnamefont {Pletyukhov}},
  \bibinfo {author} {\bibfnamefont {V.}~\bibnamefont {Gritsev}}, \bibinfo
  {author} {\bibfnamefont {G.}~\bibnamefont {Blatter}},\ and\ \bibinfo {author}
  {\bibfnamefont {S.}~\bibnamefont {Schmidt}},\ }\bibfield  {title} {\bibinfo
  {title} {Tunable, nonlinear hong-ou-mandel interferometer},\ }\href
  {https://doi.org/10.1103/PhysRevA.91.033816} {\bibfield  {journal} {\bibinfo
  {journal} {Phys. Rev. A}\ }\textbf {\bibinfo {volume} {91}},\ \bibinfo
  {pages} {033816} (\bibinfo {year} {2015})}\BibitemShut {NoStop}%
\bibitem [{\citenamefont {Ralley}\ \emph {et~al.}(2015)\citenamefont {Ralley},
  \citenamefont {Lerner},\ and\ \citenamefont {Yurkevich}}]{Ralley2015_scirep}%
  \BibitemOpen
  \bibfield  {author} {\bibinfo {author} {\bibfnamefont {K.~A.}\ \bibnamefont
  {Ralley}}, \bibinfo {author} {\bibfnamefont {I.~V.}\ \bibnamefont {Lerner}},\
  and\ \bibinfo {author} {\bibfnamefont {I.~V.}\ \bibnamefont {Yurkevich}},\
  }\bibfield  {title} {\bibinfo {title} {Hong-ou-mandel interference with a
  single atom},\ }\href {https://doi.org/10.1038/srep13947} {\bibfield
  {journal} {\bibinfo  {journal} {Scientific Reports}\ }\textbf {\bibinfo
  {volume} {5}},\ \bibinfo {pages} {13947} (\bibinfo {year}
  {2015})}\BibitemShut {NoStop}%
\bibitem [{\citenamefont {Njoya~Mforifoum}\ \emph {et~al.}(2025)\citenamefont
  {Njoya~Mforifoum}, \citenamefont {Buchleitner},\ and\ \citenamefont
  {Dufour}}]{NjoyaMforifoum2025}%
  \BibitemOpen
  \bibfield  {author} {\bibinfo {author} {\bibfnamefont {M.~K.}\ \bibnamefont
  {Njoya~Mforifoum}}, \bibinfo {author} {\bibfnamefont {A.}~\bibnamefont
  {Buchleitner}},\ and\ \bibinfo {author} {\bibfnamefont {G.}~\bibnamefont
  {Dufour}},\ }\bibfield  {title} {\bibinfo {title} {Hong-ou-mandel
  interference on a lattice: Symmetries and interactions},\ }\href
  {https://doi.org/https://doi.org/10.1002/andp.202400132} {\bibfield
  {journal} {\bibinfo  {journal} {Annalen der Physik}\ }\textbf {\bibinfo
  {volume} {537}},\ \bibinfo {pages} {2400132} (\bibinfo {year}
  {2025})}\BibitemShut {NoStop}%
\bibitem [{\citenamefont {Lopes}\ \emph {et~al.}(2015)\citenamefont {Lopes},
  \citenamefont {Imanaliev}, \citenamefont {Aspect}, \citenamefont {Cheneau},
  \citenamefont {Boiron},\ and\ \citenamefont {Westbrook}}]{Lopes_Nature_2015}%
  \BibitemOpen
  \bibfield  {author} {\bibinfo {author} {\bibfnamefont {R.}~\bibnamefont
  {Lopes}}, \bibinfo {author} {\bibfnamefont {A.}~\bibnamefont {Imanaliev}},
  \bibinfo {author} {\bibfnamefont {A.}~\bibnamefont {Aspect}}, \bibinfo
  {author} {\bibfnamefont {M.}~\bibnamefont {Cheneau}}, \bibinfo {author}
  {\bibfnamefont {D.}~\bibnamefont {Boiron}},\ and\ \bibinfo {author}
  {\bibfnamefont {C.~I.}\ \bibnamefont {Westbrook}},\ }\bibfield  {title}
  {\bibinfo {title} {Atomic hong--ou--mandel experiment},\ }\href
  {https://doi.org/10.1038/nature14331} {\bibfield  {journal} {\bibinfo
  {journal} {Nature}\ }\textbf {\bibinfo {volume} {520}},\ \bibinfo {pages}
  {66} (\bibinfo {year} {2015})}\BibitemShut {NoStop}%
\bibitem [{\citenamefont {Toyoda}\ \emph {et~al.}(2015)\citenamefont {Toyoda},
  \citenamefont {Hiji}, \citenamefont {Noguchi},\ and\ \citenamefont
  {Urabe}}]{Toyoda_Nature_2015}%
  \BibitemOpen
  \bibfield  {author} {\bibinfo {author} {\bibfnamefont {K.}~\bibnamefont
  {Toyoda}}, \bibinfo {author} {\bibfnamefont {R.}~\bibnamefont {Hiji}},
  \bibinfo {author} {\bibfnamefont {A.}~\bibnamefont {Noguchi}},\ and\ \bibinfo
  {author} {\bibfnamefont {S.}~\bibnamefont {Urabe}},\ }\bibfield  {title}
  {\bibinfo {title} {Hong--ou--mandel interference of two phonons in trapped
  ions},\ }\href {https://doi.org/10.1038/nature15735} {\bibfield  {journal}
  {\bibinfo  {journal} {Nature}\ }\textbf {\bibinfo {volume} {527}},\ \bibinfo
  {pages} {74} (\bibinfo {year} {2015})}\BibitemShut {NoStop}%
\bibitem [{\citenamefont {Heuck}\ \emph {et~al.}(2020)\citenamefont {Heuck},
  \citenamefont {Jacobs},\ and\ \citenamefont {Englund}}]{Heuck_PRA_2020}%
  \BibitemOpen
  \bibfield  {author} {\bibinfo {author} {\bibfnamefont {M.}~\bibnamefont
  {Heuck}}, \bibinfo {author} {\bibfnamefont {K.}~\bibnamefont {Jacobs}},\ and\
  \bibinfo {author} {\bibfnamefont {D.~R.}\ \bibnamefont {Englund}},\
  }\bibfield  {title} {\bibinfo {title} {Photon-photon interactions in
  dynamically coupled cavities},\ }\href
  {https://doi.org/10.1103/PhysRevA.101.042322} {\bibfield  {journal} {\bibinfo
   {journal} {Phys. Rev. A}\ }\textbf {\bibinfo {volume} {101}},\ \bibinfo
  {pages} {042322} (\bibinfo {year} {2020})}\BibitemShut {NoStop}%
\bibitem [{\citenamefont {Krastanov}\ \emph {et~al.}(2022)\citenamefont
  {Krastanov}, \citenamefont {Jacobs}, \citenamefont {Gilbert}, \citenamefont
  {Englund},\ and\ \citenamefont {Heuck}}]{krastanov2022controlled}%
  \BibitemOpen
  \bibfield  {author} {\bibinfo {author} {\bibfnamefont {S.}~\bibnamefont
  {Krastanov}}, \bibinfo {author} {\bibfnamefont {K.}~\bibnamefont {Jacobs}},
  \bibinfo {author} {\bibfnamefont {G.}~\bibnamefont {Gilbert}}, \bibinfo
  {author} {\bibfnamefont {D.~R.}\ \bibnamefont {Englund}},\ and\ \bibinfo
  {author} {\bibfnamefont {M.}~\bibnamefont {Heuck}},\ }\bibfield  {title}
  {\bibinfo {title} {Controlled-phase gate by dynamic coupling of photons to a
  two-level emitter},\ }\href
  {https://www.nature.com/articles/s41534-022-00604-5} {\bibfield  {journal}
  {\bibinfo  {journal} {npj Quantum Information}\ }\textbf {\bibinfo {volume}
  {8}},\ \bibinfo {pages} {103} (\bibinfo {year} {2022})}\BibitemShut {NoStop}%
\bibitem [{\citenamefont {Cilluffo}\ \emph {et~al.}(2020)\citenamefont
  {Cilluffo}, \citenamefont {Carollo}, \citenamefont {Lorenzo}, \citenamefont
  {Gross}, \citenamefont {Palma},\ and\ \citenamefont
  {Ciccarello}}]{cilluffo_collisionalPRR}%
  \BibitemOpen
  \bibfield  {author} {\bibinfo {author} {\bibfnamefont {D.}~\bibnamefont
  {Cilluffo}}, \bibinfo {author} {\bibfnamefont {A.}~\bibnamefont {Carollo}},
  \bibinfo {author} {\bibfnamefont {S.}~\bibnamefont {Lorenzo}}, \bibinfo
  {author} {\bibfnamefont {J.~A.}\ \bibnamefont {Gross}}, \bibinfo {author}
  {\bibfnamefont {G.~M.}\ \bibnamefont {Palma}},\ and\ \bibinfo {author}
  {\bibfnamefont {F.}~\bibnamefont {Ciccarello}},\ }\bibfield  {title}
  {\bibinfo {title} {Collisional picture of quantum optics with giant
  emitters},\ }\href {https://doi.org/10.1103/PhysRevResearch.2.043070}
  {\bibfield  {journal} {\bibinfo  {journal} {Phys. Rev. Res.}\ }\textbf
  {\bibinfo {volume} {2}},\ \bibinfo {pages} {043070} (\bibinfo {year}
  {2020})}\BibitemShut {NoStop}%
\bibitem [{\citenamefont {Loudon}(2000)}]{Loudon_book_2000}%
  \BibitemOpen
  \bibfield  {author} {\bibinfo {author} {\bibfnamefont {R.}~\bibnamefont
  {Loudon}},\ }\href {https://doi.org/10.1093/oso/9780198501770.001.0001}
  {\emph {\bibinfo {title} {The Quantum Theory of Light}}},\ \bibinfo {edition}
  {3rd}\ ed.\ (\bibinfo  {publisher} {Oxford University Press},\ \bibinfo
  {address} {Oxford},\ \bibinfo {year} {2000})\BibitemShut {NoStop}%
\bibitem [{\citenamefont {Bundgaard-Nielsen}\ \emph {et~al.}(2025)\citenamefont
  {Bundgaard-Nielsen}, \citenamefont {Englund}, \citenamefont {Heuck},\ and\
  \citenamefont {Krastanov}}]{BundgaardNielsen_Quantum_2025}%
  \BibitemOpen
  \bibfield  {author} {\bibinfo {author} {\bibfnamefont {M.}~\bibnamefont
  {Bundgaard-Nielsen}}, \bibinfo {author} {\bibfnamefont {D.}~\bibnamefont
  {Englund}}, \bibinfo {author} {\bibfnamefont {M.}~\bibnamefont {Heuck}},\
  and\ \bibinfo {author} {\bibfnamefont {S.}~\bibnamefont {Krastanov}},\
  }\bibfield  {title} {\bibinfo {title} {Waveguide{QED}.jl: {A}n {E}fficient
  {F}ramework for {S}imulating {N}on-{M}arkovian {W}aveguide {Q}uantum
  {E}lectrodynamics},\ }\href {https://doi.org/10.22331/q-2025-04-17-1710}
  {\bibfield  {journal} {\bibinfo  {journal} {{Quantum}}\ }\textbf {\bibinfo
  {volume} {9}},\ \bibinfo {pages} {1710} (\bibinfo {year} {2025})}\BibitemShut
  {NoStop}%
\bibitem [{wav()}]{waveguideqed_ONLINE_REPOSITORY}%
  \BibitemOpen
  \href@noop {} {\bibinfo {title} {$\text{WaveguideQED.jl}$}},\ \bibinfo {note}
  {\href{https://qojulia.github.io/WaveguideQED.jl/dev/}{Online repository} for
  M. Bundgaard-Nielsen \textit{et al.}, Quantum 9, 1710 (2025)}\BibitemShut
  {NoStop}%
\bibitem [{\citenamefont {Pichler}\ and\ \citenamefont
  {Zoller}(2016)}]{PhysRevLett.116.093601}%
  \BibitemOpen
  \bibfield  {author} {\bibinfo {author} {\bibfnamefont {H.}~\bibnamefont
  {Pichler}}\ and\ \bibinfo {author} {\bibfnamefont {P.}~\bibnamefont
  {Zoller}},\ }\bibfield  {title} {\bibinfo {title} {Photonic circuits with
  time delays and quantum feedback},\ }\href
  {https://doi.org/10.1103/PhysRevLett.116.093601} {\bibfield  {journal}
  {\bibinfo  {journal} {Phys. Rev. Lett.}\ }\textbf {\bibinfo {volume} {116}},\
  \bibinfo {pages} {093601} (\bibinfo {year} {2016})}\BibitemShut {NoStop}%
\bibitem [{\citenamefont {Arranz~Regidor}\ \emph {et~al.}(2021)\citenamefont
  {Arranz~Regidor}, \citenamefont {Crowder}, \citenamefont {Carmichael},\ and\
  \citenamefont {Hughes}}]{PhysRevResearch.3.023030}%
  \BibitemOpen
  \bibfield  {author} {\bibinfo {author} {\bibfnamefont {S.}~\bibnamefont
  {Arranz~Regidor}}, \bibinfo {author} {\bibfnamefont {G.}~\bibnamefont
  {Crowder}}, \bibinfo {author} {\bibfnamefont {H.}~\bibnamefont
  {Carmichael}},\ and\ \bibinfo {author} {\bibfnamefont {S.}~\bibnamefont
  {Hughes}},\ }\bibfield  {title} {\bibinfo {title} {Modeling quantum
  light-matter interactions in waveguide qed with retardation, nonlinear
  interactions, and a time-delayed feedback: Matrix product states versus a
  space-discretized waveguide model},\ }\href
  {https://doi.org/10.1103/PhysRevResearch.3.023030} {\bibfield  {journal}
  {\bibinfo  {journal} {Phys. Rev. Res.}\ }\textbf {\bibinfo {volume} {3}},\
  \bibinfo {pages} {023030} (\bibinfo {year} {2021})}\BibitemShut {NoStop}%
\bibitem [{\citenamefont {Magnifico}\ \emph {et~al.}(2025)\citenamefont
  {Magnifico}, \citenamefont {Maffei}, \citenamefont {Pomarico}, \citenamefont
  {Das}, \citenamefont {Facchi}, \citenamefont {Pascazio},\ and\ \citenamefont
  {Pepe}}]{gtf6-zb57}%
  \BibitemOpen
  \bibfield  {author} {\bibinfo {author} {\bibfnamefont {G.}~\bibnamefont
  {Magnifico}}, \bibinfo {author} {\bibfnamefont {M.}~\bibnamefont {Maffei}},
  \bibinfo {author} {\bibfnamefont {D.}~\bibnamefont {Pomarico}}, \bibinfo
  {author} {\bibfnamefont {D.}~\bibnamefont {Das}}, \bibinfo {author}
  {\bibfnamefont {P.}~\bibnamefont {Facchi}}, \bibinfo {author} {\bibfnamefont
  {S.}~\bibnamefont {Pascazio}},\ and\ \bibinfo {author} {\bibfnamefont
  {F.~V.}\ \bibnamefont {Pepe}},\ }\bibfield  {title} {\bibinfo {title}
  {Non-markovian dynamics of generation of bound states in the continuum via
  single-photon scattering},\ }\href {https://doi.org/10.1103/gtf6-zb57}
  {\bibfield  {journal} {\bibinfo  {journal} {Phys. Rev. Res.}\ }\textbf
  {\bibinfo {volume} {7}},\ \bibinfo {pages} {033249} (\bibinfo {year}
  {2025})}\BibitemShut {NoStop}%
\bibitem [{\citenamefont {Arranz~Regidor}\ \emph {et~al.}(2025)\citenamefont
  {Arranz~Regidor}, \citenamefont {Knorr},\ and\ \citenamefont
  {Hughes}}]{lp1b-yswm}%
  \BibitemOpen
  \bibfield  {author} {\bibinfo {author} {\bibfnamefont {S.}~\bibnamefont
  {Arranz~Regidor}}, \bibinfo {author} {\bibfnamefont {A.}~\bibnamefont
  {Knorr}},\ and\ \bibinfo {author} {\bibfnamefont {S.}~\bibnamefont
  {Hughes}},\ }\bibfield  {title} {\bibinfo {title} {Theory and simulations of
  few-photon fock state pulses strongly interacting with a single qubit in a
  waveguide: Exact population dynamics and time-dependent spectra},\ }\href
  {https://doi.org/10.1103/lp1b-yswm} {\bibfield  {journal} {\bibinfo
  {journal} {Phys. Rev. Res.}\ }\textbf {\bibinfo {volume} {7}},\ \bibinfo
  {pages} {023295} (\bibinfo {year} {2025})}\BibitemShut {NoStop}%
\bibitem [{\citenamefont {Capurso}\ \emph {et~al.}(2026)\citenamefont
  {Capurso}, \citenamefont {Calajó}, \citenamefont {Montangero}, \citenamefont
  {Pascazio}, \citenamefont {Pepe}, \citenamefont {Maffei}, \citenamefont
  {Magnifico},\ and\ \citenamefont {Facchi}}]{Capurso_2026}%
  \BibitemOpen
  \bibfield  {author} {\bibinfo {author} {\bibfnamefont {R.~L.}\ \bibnamefont
  {Capurso}}, \bibinfo {author} {\bibfnamefont {G.}~\bibnamefont {Calajó}},
  \bibinfo {author} {\bibfnamefont {S.}~\bibnamefont {Montangero}}, \bibinfo
  {author} {\bibfnamefont {S.}~\bibnamefont {Pascazio}}, \bibinfo {author}
  {\bibfnamefont {F.~V.}\ \bibnamefont {Pepe}}, \bibinfo {author}
  {\bibfnamefont {M.}~\bibnamefont {Maffei}}, \bibinfo {author} {\bibfnamefont
  {G.}~\bibnamefont {Magnifico}},\ and\ \bibinfo {author} {\bibfnamefont
  {P.}~\bibnamefont {Facchi}},\ }\bibfield  {title} {\bibinfo {title}
  {Superradiant decay in non-{Markovian} waveguide quantum electrodynamics},\
  }\href {https://doi.org/10.1038/s42005-026-02722-4} {\bibfield  {journal}
  {\bibinfo  {journal} {Communications Physics}\ }\textbf {\bibinfo {volume}
  {9}},\ \bibinfo {pages} {342} (\bibinfo {year} {2026})}\BibitemShut {NoStop}%
\bibitem [{\citenamefont {ReCaS-Bari}()}]{RECAS}%
  \BibitemOpen
  \bibfield  {author} {\bibinfo {author} {\bibnamefont {ReCaS-Bari}},\
  }\href@noop {} {\bibinfo {title} {https://www.recas-bari.it}}\BibitemShut
  {NoStop}%
\end{thebibliography}%



\newpage



\end{document}